# Average ChatGPT research quality scores vary depending on how authors introduce their findings

Kayvan Kousha
Statistical Cybermetrics and Research Evaluation Group, Business School, University of Wolverhampton, UK. https://orcid.org/0000-0003-4827-971X; k.kousha@wlv.ac.uk

Mike Thelwall
School of Information, Journalism and Communication, University of Sheffield, UK. https://orcid.org/0000-0001-6065-205X; m.a.thelwall@sheffield.ac.uk

Research quality scores from large language models seem to be useful for research assessment purposes but it is not known if they are sensitive to how authors summarise their findings, rather than just research quality. To systematically investigate this, we compared mean ChatGPT scores for articles with and without each of 128 common phrases introducing findings, using abstracts from 98,807 journal articles submitted to the UK Research Excellence Framework (REF) 2021. All the 20 phrases with the largest positive score differences began with “we” (17) or “our” (3), even though not all “we” phrases were associated with higher scores. For instance, the mean score was 0.551 points higher on the 1–4 scale for articles with “we show” than for those with “the results show”. In all four REF panels mean scores were highest for abstracts with two or more distinct “we” reporting phrases. Articles with a “we” reporting phrase had higher mean scores in all 31 subject areas with at least 30 abstracts in each group. Articles with a ‘we’ reporting phrase also tended to rank more highly relative to rankings based on departmental REF averages than articles without a ‘we’ reporting phrase in 27 out of 31 subjects tested. Nevertheless, score differences were smaller within the journals studied as well as in an exploratory test in which only the reporting phrase in each abstract was changed. Overall, however, the results give clear and worrying evidence that reporting styles influence ChatGPT scores for published journal articles, irrespective of the quality of the underlying research.

## Introduction

Authors can summarise a result in an abstract through many phrases such as “we show”, “our results show” or “the findings show”. These choices may be influenced by disciplinary norms or journal guidance, as well as personal choice. For example, authors used “we” to refer to themselves 39.3 times per 10,000 words in physics articles, compared with 1.4 times in philosophy articles. However, the corresponding rates for “I” were 0.0 in physics and 35.6 in philosophy (Hyland, 2001, p. 212), with this norm being established perhaps because physics is much more collaborative. Journals can also encourage particular ways of reporting findings. For example, Nature’s guide to writing a summary paragraph recommends using “here we show” or equivalent wording to introduce the main result. Its annotated example uses “We found” to explain the main result, “Our results demonstrate” to place it in a wider context and “We anticipate” to provide a broader perspective (Nature, 2019). Hence, authors submitting to Nature may consider similar wording to summarise their findings in their abstract. If large language models are sensitive to the exact wording of claims, they may value an article more if it conforms to a prestigious writing style, such as that of Nature.

In an earlier study of journal articles submitted to REF 2021, “here we show that” was common in several prominent journals and was associated with higher expert scores for individual articles in several health and life science fields (Thelwall et al., 2023a). In clinical medicine, “we” was also more common in the titles or abstracts of articles with higher ChatGPT scores (Thelwall et al., 2025), perhaps because as a second order effect of its use in prestigious journals. Abstracts of highly cited articles had more personal pronouns than abstracts of uncited articles in another study (Hu et al., 2021) and previous studies have linked characteristics such as length and readability to citation impact (Kousha & Thelwall, 2024). If phrases such as “we show” often appear in high-quality articles, partly because journals such as Nature encourage similar wording, LLMs may learn during training to associate those phrases with higher research quality. In REF 2021, articles with more authors tended to receive higher expert quality scores in the health, life and physical sciences (Thelwall et al., 2023b) so if larger teams also use “we” more often, team size may explain why articles with this wording tend to receive higher LLM scores.

If first-person reporting is more common in articles from these journals and those articles are represented in the training data, LLMs may learn to associate phrases such as “we show” with higher research quality. For example, ChatGPT-4 was trained on publicly available and licensed material to predict what comes next in a text (OpenAI, 2023). If a phrase such as “we show” often appears alongside descriptions of novel contributions, rigorous methods or findings with important implications, a model may learn to associate that phrase with higher research quality. A model may rely more on such wording when assessing summary texts, such as a title and abstract, because they provide less detail about the research than the full article.

There is evidence that LLM scores vary with some textual features of academic writing. In a large-scale analysis of REF 2021 articles, abstracts with explicit novelty claims such as “for the first time” tended to receive higher ChatGPT scores (Kousha & Thelwall, 2026a). Higher ChatGPT scores were also associated with more complex language, including longer sentences and more syllables per word (Kousha & Thelwall, 2026b).

In an experiment using review criteria from five computer science conferences and 128 preprints per conference, rephrasing abstracts while preserving their main claims could increase LLM review scores (Kaneko, 2026). Another experiment using 120 submissions to the International Conference on Learning Representations (ICLR) also found that more assertive novelty claims generally received higher scores than more cautious wording across the abstract and main text (Li et al., 2026). A study of 504 ICLR 2026 submissions also found that all six LLM reviewers gave higher mean scores to more confident wording versions than to more cautious versions of the same papers (Vasu et al., 2026). In a separate experiment with 60 ICLR submissions, full manuscripts were revised by LLMs using feedback from initial AI reviews. The revised versions were generally given higher scores than the originals by AI reviewers. The study concluded that “LLM reviewers are easy to game through stylistic changes rather than scientific results” (Baumann et al., 2026). In another study when the same AI generated abstracts were paired with different titles, such as titles that began with the name of the proposed method (e.g., ImageFusion or VisionNet), they received higher ratings for clarity, originality and significance than with more descriptive titles or titles phrased as questions (Du, 2025). These experiments suggest that how authors present their research may influence LLM scores even when the underlying research is the same.

Although scoring articles based on their titles and abstracts alone makes it practical to assess large numbers of articles with LLMs (e.g., Thelwall, 2025, 2026a), summaries provide limited detail about the methods and the evidence supporting the findings. Authors may report their main finding more strongly in the abstract than in the discussion of the same article (Thelwall, 2026b). Thus, different writing styles or wordings may influence the score an LLM assigns when it assesses the article from its title and abstract alone. This study investigates how ChatGPT scores differ with the phrases used to introduce findings in abstracts. We compare mean scores for articles with and without each phrase and make direct comparisons between phrases that use the same verb form. We assess how score differences associated with “we” reporting vary across subjects. We also compare ChatGPT rank gains for articles with and without a “we” reporting phrase using departmental REF average scores (a widely used quality proxy) as the benchmark. The following research questions drive the study.

**RQ1**. How do mean overall ChatGPT scores differ between articles with and without each common reporting phrase (e.g., “we reveal” or “the findings indicate”), and between articles using phrases with the same verb form (e.g., “we show” and “the results show”)?

**RQ2.** Within each REF panel (out of four REF groupings), do mean overall ChatGPT scores differ among articles with abstracts containing zero, one or at least two distinct “we” reporting phrases?

**RQ3.** Within each Unit of Assessment (UoA), do mean overall ChatGPT scores differ between articles with and without a “we” reporting phrase?

**RQ4.** Do articles with a “we” reporting phrase in their abstracts tend to have greater rank gains than articles without one when ChatGPT rankings are compared with departmental REF average scores across UoAs?

## Data and methods

### *Articles and ChatGPT scores*

The article data, ChatGPT scores and expert proxy scores came from an earlier large-scale study of journal articles submitted to the UK Research Excellence Framework (REF) 2021 (Thelwall, 2026a). We analysed 98,807 unique articles with abstracts and overall ChatGPT scores. The earlier study used the OpenAI Batch API to score titles and abstracts on the REF 1–4 scale, using prompts based on the REF 2021 criteria of originality, significance and rigour (Research Excellence Framework, 2019). Each model (Chatgpt-4o, ChatGPT-4o mini and ChatGPT-5 mini) scored each article five times and these scores were averaged for each model. We used the combined overall ChatGPT score supplied in the source data from Thelwall (2026a). This score was available for 98,807 unique articles with usable abstracts and was used for the main score and rank comparisons.

In REF 2021, the 34 subject areas, known as Units of Assessment (UoAs), were grouped into four broad panels broadly covering medicine, health and life sciences (Panel A), physical sciences, engineering and mathematics (Panel B), social sciences (Panel C), and arts and humanities (Panel D). The same article could be submitted to more than one UoA. Hence, we counted each article once in the full sample and once within each UoA and panel in which it was submitted.

### *Identifying reporting phrases*

We compiled a set of phrases used to report findings in abstracts. Studies of research abstracts provided examples such as “we show that” and “our findings show that” (Hyland & Tse, 2005). In abstracts from eight electrical and electronic engineering journals, “we show that” was the third most frequent three-word sequence beginning with “we” (Wang et al., 2021). In applied linguistics abstracts, authors used both “we” and “I” with verbs such as “find” and “show” to report results (Li, 2021). Earlier studies of REF 2021 articles also helped us choose terms. “Here we show that” was associated with higher expert scores in several health and life science fields, and “we demonstrate that” was associated with higher scores in Computer Science and Informatics. “Results showed” was associated with lower scores in Engineering (Thelwall et al., 2023a). In Clinical Medicine, words such as “we”, “our”, “show” and “reveal” appeared in the titles or abstracts of a larger share of articles with higher ChatGPT scores. “Result” and “study” were more common among articles with lower scores (Thelwall et al., 2025). We included phrases with the same verb form and different subjects, such as “we show” and “the results show”, to compare their associations with ChatGPT scores.

We added other manually identified terms used to report or interpret findings. For instance, we included verbs such as “confirm”, “prove”, “discover” and “yield” and nouns such as “evidence”, “estimates” and “simulations”. The final dictionary contained 26 reporting verbs and their forms and 17 noun groups (Table A2). We used the nouns to identify grammatical subjects such as “our results”, “the findings” and “this study”. We also included “we” and “I” as subjects. We used a script to search the abstracts. After each recognised pronoun or noun, we checked up to seven words ahead in the same sentence for a listed verb form. We recorded each accepted phrase in lowercase from the start of the subject through the verb, keeping any words in between. For example, in “We further demonstrate that …”, “demonstrate” is two words after “we”, so we recorded “we further demonstrate”. We excluded matches with signals to earlier work, such as “we previously found” and counted each distinct phrase once per abstract.

The search identified 5,139 distinct phrases in 98,807 scored abstracts. To keep the number of comparisons manageable and focus on commonly used reporting phrases, we compared scores for the 128 phrases that each appeared in at least 100 scored abstracts (Table A1). For example, although “analysis yielded” was the most common phrase using a form of “yield”, it appeared in only 22 scored abstracts and fell below the threshold. For the UoA score comparisons and the main summary of rank gains, an abstract was counted in the “we” group if it contained at least one recognised “we” reporting phrase (including phrases found in fewer than 100 abstracts). The minimum here applied to the number of articles in each group within a UoA. We needed at least 30 articles with a recognised “we” phrase and at least 30 without one to reduce the influence of very small groups.

### *Score and rank comparisons*

For each reporting phrase (RQ1), we subtracted the mean overall ChatGPT score for all other articles from the mean for articles whose abstracts contained the phrase. For pairs with the same verb form, such as “we show” and “the results show”, we compared articles whose abstracts contained exactly one of the two phrases. For RQ2, we compared mean scores within each REF panel for articles whose abstracts had zero, one or at least two distinct “we” reporting phrases. For RQ3, we compared mean scores within each UoA between articles with and without a recognised “we” reporting phrase in their abstracts. For RQ4, we used the submitting department’s mean REF score for journal articles as a proxy for the deleted individual article scores (Thelwall, 2026a). Within each UoA, we ranked articles from lowest to highest on each measure, assigning average ranks to articles with the same score. Rank gain was the ChatGPT percentile rank minus the REF percentile rank. We ranked these gains within each UoA and compared the mean ranks of articles with and without a “we” reporting phrase. The score comparisons (RQ3) and the main rank gain analysis (RQ4) required at least 30 articles in each group within a UoA for meaningful analysis.

# Results

## *Overall ChatGPT score differences by reporting phrase*

Of the 128 reporting phrases found in at least 100 abstracts, we selected 12 phrases for Figure 1 to show positive, negative and near zero differences in mean overall ChatGPT scores. For each phrase, we compared the mean score of abstracts containing it with the mean for all other scored abstracts. “We show” appeared in 9,860 scored abstracts (10%). The mean score was 3.524 for abstracts having the phrase “we show” and 3.171 for those without it, a difference of +0.353 points. The differences were +0.316 points for “we demonstrate” and +0.405 points for “we reveal”. Other phrases ending in “show” had differences in both directions. For instance, the differences were +0.110 points for “our results show”, +0.158 for “these results show” and −0.230 for “the results show”. The largest negative difference in Figure 1 was for “the results showed” (−0.320 points). Mean scores were similar for abstracts with and without “we suggest” (−0.002 points), which may be used for purposes other than reporting results.

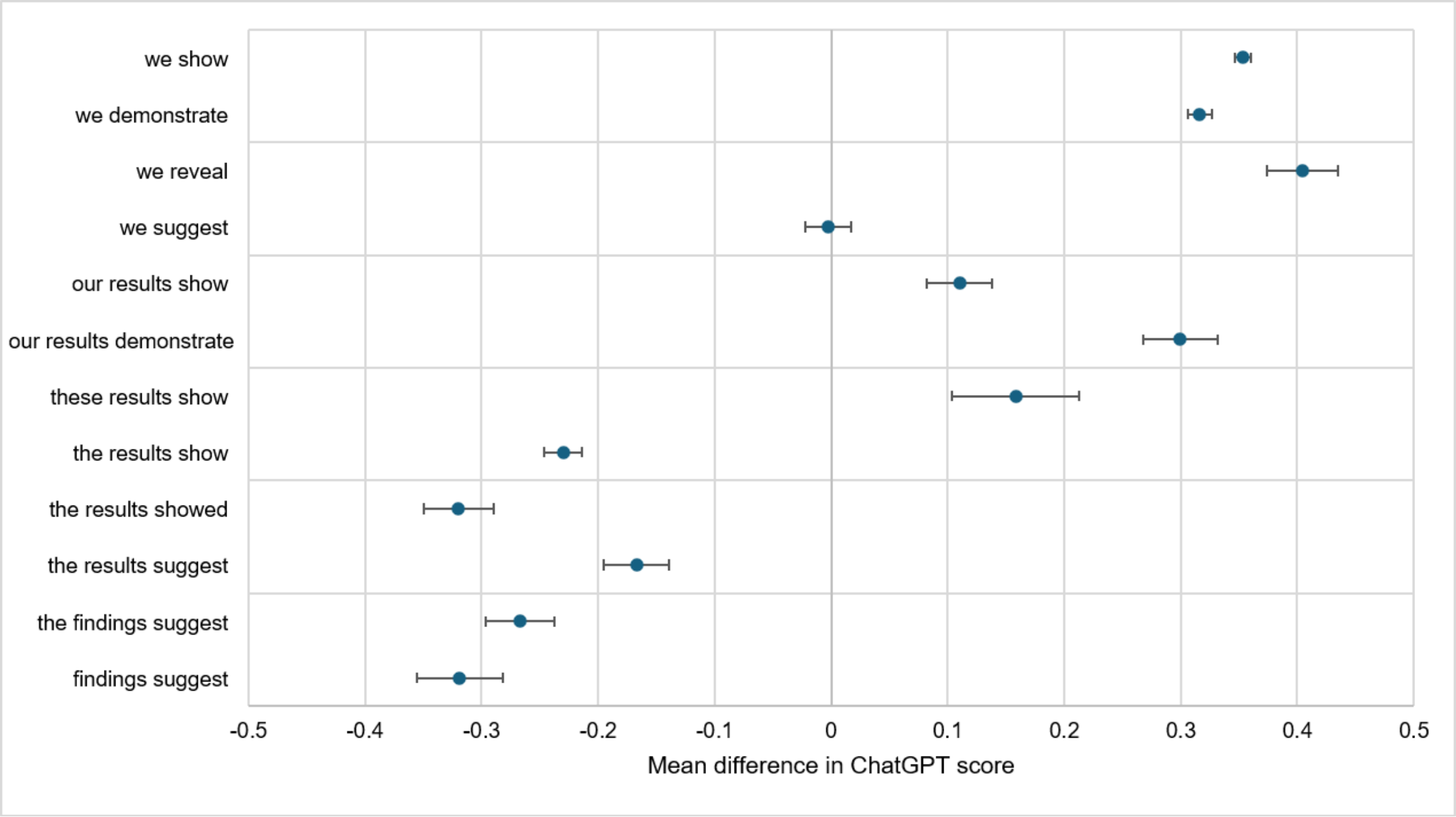

**Figure 1.** Differences in mean overall ChatGPT scores for 12 selected reporting phrases in at least 100 of the 98,807 abstracts. Each dot shows the mean score for abstracts containing the phrase minus the mean score for all scored abstracts without it. Horizontal bars show 95% confidence intervals.

Figure 2 shows the 20 phrases with largest positive and 20 with the largest negative differences in mean overall ChatGPT scores across the 128 reporting phrases. For each phrase, we compared abstracts containing it with all abstracts without it. The comparison group includes abstracts with other reporting phrases and abstracts with no recognised reporting phrase among 128 selected phrases. All 20 phrases with the largest positive differences began with “we” (17 phrases) or “our” (three phrases), indicating that first-person plural forms were associated with the largest positive differences in mean overall ChatGPT scores. The largest difference was for “we report”. The 596 abstracts containing this phrase had a mean overall ChatGPT score 0.435 points higher than the mean for all other scored abstracts. Fifteen of the 20 phrases with the largest negative differences used “findings” or “results” as the grammatical subject. These included “the findings indicate” (−0.331 points) and “the findings show” (−0.327 points). These results suggest that some first-person reporting phrases may be associated with higher overall ChatGPT scores, although differences may partly reflect journals, topics, subject areas or other factors.

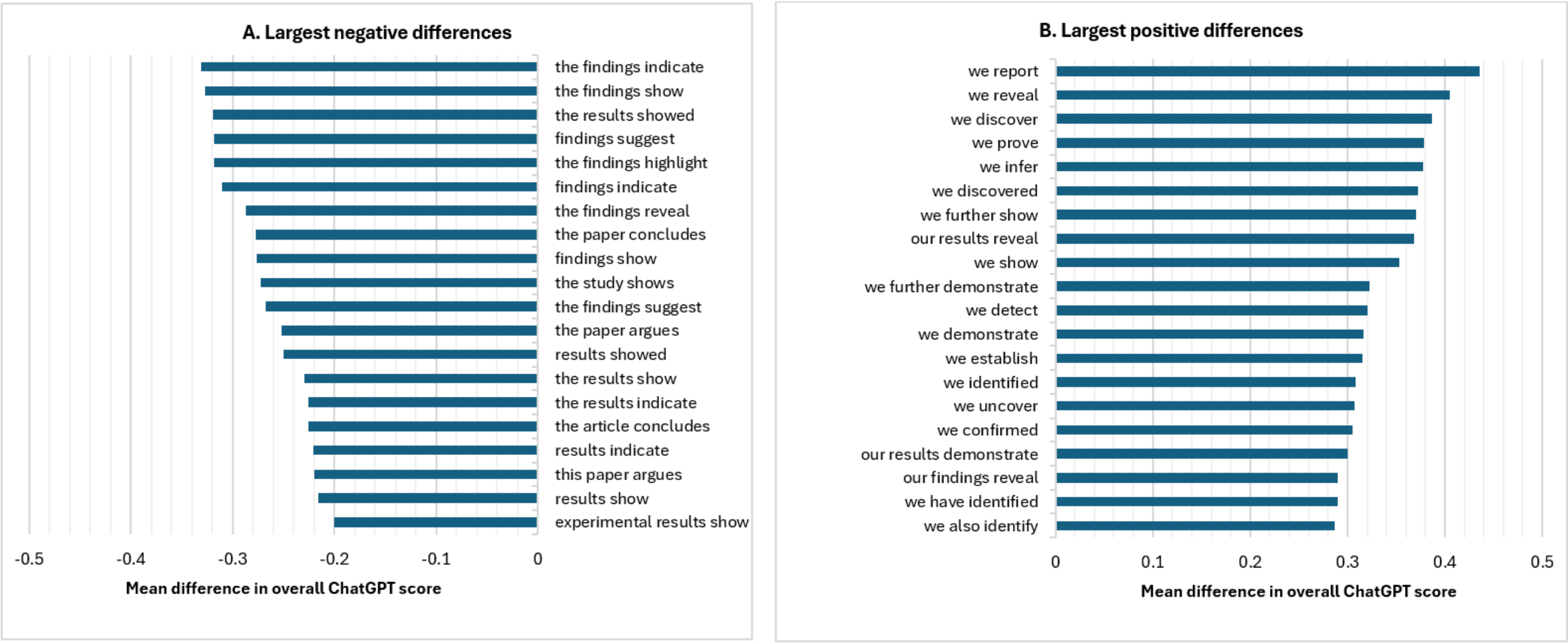

**Figure 2.** The 20 largest negative (A) and positive (B) differences in mean overall ChatGPT scores. Each bar compares abstracts containing the phrase with all other scored abstracts. Each phrase occurred in at least 100 scored abstracts.

### *Comparisons of phrases with the same verb form*

Table 1 compares phrases that use the same verb form with different subjects, such as “we show” and “the results show”. This let us assess whether the higher mean scores observed for several “we” phrases in Figures 1 and 2 also appeared when the comparison phrase used the same verb form. Each comparison included abstracts containing exactly one of the two phrases. Abstracts containing the “we” phrase had higher mean overall ChatGPT scores in all ten comparisons. The differences ranged from +0.058 points for “we highlight” compared with “the results highlight” to +0.690 points for “we reveal” compared with “the findings reveal”. Abstracts containing “we suggest” had nearly the same mean score as all abstracts without it (−0.002 points, Figure 1). However, in the direct comparison with “the results suggest”, the “we suggest” group scored 0.165 points higher on average (Table 1). This suggests that reporting findings with “we” may be related with higher mean overall ChatGPT scores even when the verb form is the same.

**Table 1.** Mean overall ChatGPT scores for abstracts using the same reporting verb form with “we”, “the results” or “the findings”.

| *“We” phrase (n)* | *Comparison phrase (n)* | *Mean with “we”* | *Comparison mean* | *Mean Difference* |
| --- | --- | --- | --- | --- |
| we show (9,838) | the results show (1,079) | 3.525 | 2.974 | +0.551 |
| we show (9,858) | the findings show (193) | 3.524 | 2.877 | +0.647 |
| we showed (328) | the results showed (352) | 3.419 | 2.887 | +0.533 |
| we demonstrate (4,188) | the results demonstrate (299) | 3.509 | 3.057 | +0.452 |
| we reveal (416) | the results reveal (123) | 3.608 | 3.052 | +0.556 |
| we reveal (417) | the findings reveal (113) | 3.609 | 2.919 | +0.690 |
| we suggest (1,222) | the results suggest (519) | 3.203 | 3.038 | +0.165 |
| we suggest (1,220) | the findings suggest (428) | 3.205 | 2.941 | +0.263 |
| we highlight (362) | the results highlight (122) | 3.184 | 3.126 | +0.058 |
| we highlight (362) | the findings highlight (121) | 3.186 | 2.887 | +0.298 |

### *Number of different “we” reporting phrases and ChatGPT scores*

We investigated whether abstracts using more distinct “we” reporting phrases had higher mean overall ChatGPT scores within each REF panel. We grouped abstracts by whether they contained zero, one or at least two distinct “we” reporting phrases. For example, an abstract containing both “we show” and “we suggest” was assigned to the group with two or more phrases. The count included all recognised “we” reporting phrases, including those found in fewer than 100 abstracts. The zero phrases group included abstracts with no recognised “we” reporting phrases. In all four panels, abstracts containing one “we” reporting phrase had higher mean overall ChatGPT scores than those containing none (Figure 3). The difference was largest in Panel B (+0.291 points), followed by Panels A (+0.273), C (+0.144) and D (+0.092). Abstracts having two or more distinct phrases had the highest mean scores in every panel. Nonetheless, the difference between this group and the one phrase group ranged from +0.027 to +0.067 points and was much smaller than the difference between zero and one phrase in every panel.

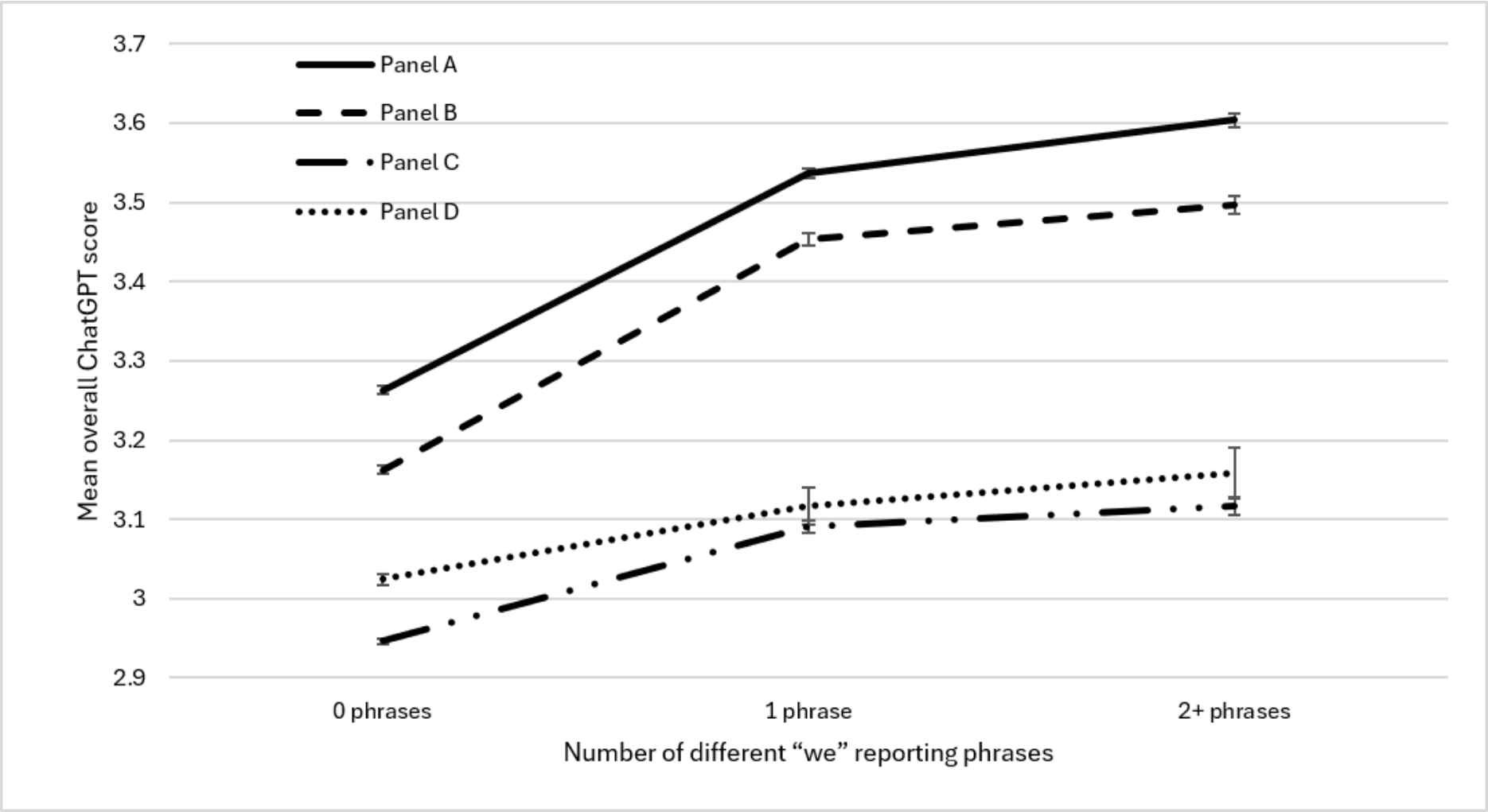

**Figure 3.** Mean overall ChatGPT scores for abstracts with zero, one or two or more distinct “we” reporting phrases across the four REF panels. Error bars show 95% confidence intervals.

### *Score differences within REF UoAs*

To see whether the differences in mean overall ChatGPT scores also appeared within individual subject areas, we compared abstracts with and without a recognised “we” reporting phrase within each REF UoA. Each comparison required at least 30 abstracts in each group to reduce the influence of individual scores. Abstracts with a recognised “we” reporting phrase had higher mean scores in all 31 UoAs that met the threshold (Figure 4). The differences ranged from 0.039 points in Area Studies to 0.310 points in Allied Health Professions, Dentistry, Nursing and Pharmacy. Area Studies was the only UoA with a 95% confidence interval that included zero. Classics, Theology and Religious Studies, and Music, Performing Arts and Film each had fewer than 30 scored abstracts in at least one group. The three UoAs appear as asterisked labels without plotted estimates in Figure 4.

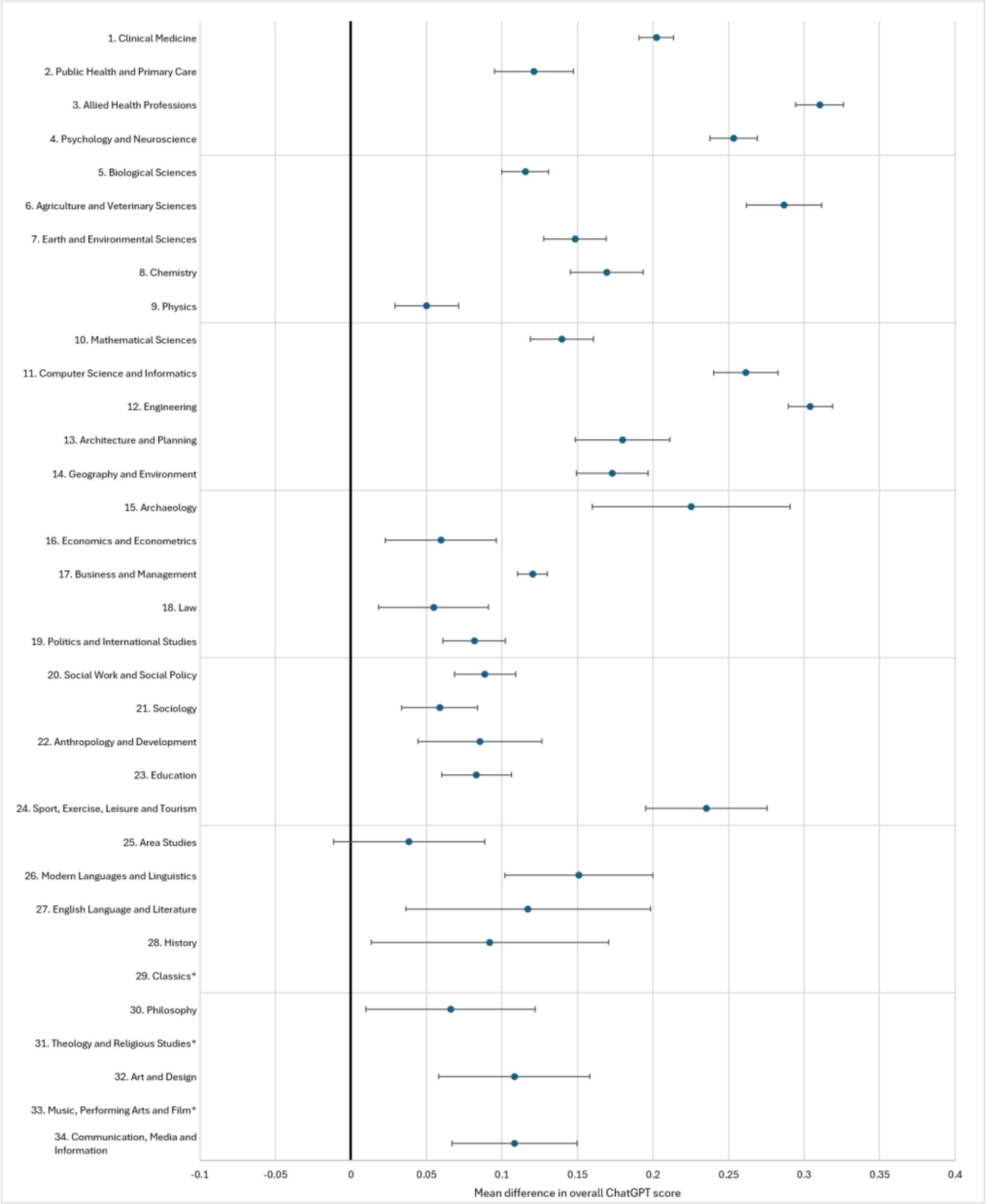

**Figure 4.** Differences in mean overall ChatGPT scores between abstracts with and without a recognised “we” reporting phrase, by REF Unit of Assessment (UoA). Positive values indicate higher mean scores for abstracts containing a recognised phrase. Dots show the mean differences, and horizontal bars show 95% confidence intervals. Asterisks mark UoAs with fewer than 30 scored abstracts in at least one group.

### *ChatGPT rank gains relative to departmental REF averages*

Using departmental REF averages as a proxy for expert scores for individual articles, we compared ChatGPT rank gains for articles with and without a recognised “we” reporting phrase in their abstracts (Figure 5). Articles with a recognised phrase had a higher mean rank of gains in 27 of the 31 UoAs with at least 30 articles in each group. When all 34 UoAs were included, including the three marked with an asterisk, the mean-rank difference was positive in 29 UoAs. In Clinical Medicine, the mean rank of the gains was 5,365.1 for articles with a recognised “we” reporting phrase and 4,311.6 for articles without one, a difference of 1,053.5. In History, the difference was close to zero. We focused on the direction of the differences across UoAs because their size depends partly on how many articles were ranked.

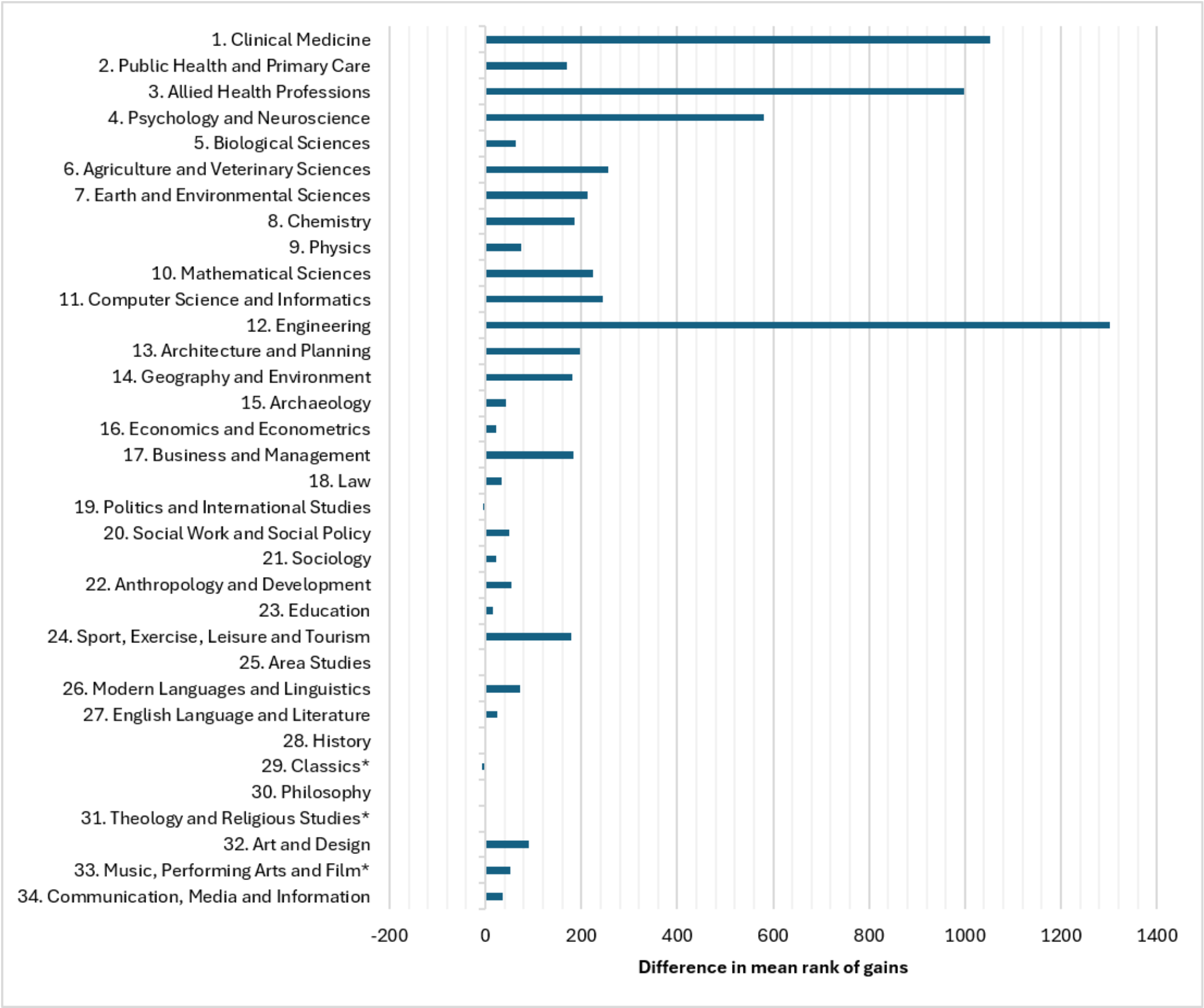

**Figure 5.** Differences in the mean rank of ChatGPT rank gains relative to departmental REF averages by Unit of Assessment. Positive values show that abstracts with a “we” reporting phrase tended to gain more rank than abstracts without one. Asterisks (*) mark comparisons with fewer than 30 abstracts in at least one group.

## Discussion

This article is limited to a single UK-based dataset and a single LLM family, ChatGPT.

### *Score differences within individual journals*

In order to assess whether part of the overall ChatGPT score gap reflected where the articles were published, we compared mean scores within each journal for articles with and without a recognised “we” reporting phrase in their abstracts. The overall gap could be larger if these phrases were more common in journals whose articles tended to receive higher ChatGPT scores. Table 2 shows the 15 journals with the largest numbers of abstracts containing such a phrase. These journals contributed 12,543 of the 98,807 articles (12.7%) in the REF 2021 sample. Articles whose abstracts contained a recognised “we” reporting phrase had higher mean overall ChatGPT scores in 12 of the 15 journals. Nevertheless, the absolute difference was below 0.05 points in 11 journals. The two largest differences were in the general journals Scientific Reports (+0.130 points) and PLOS One (+0.094 points). Moreover, in each of the 15 journals, the gap in mean ChatGPT scores between articles with and without a recognised “we” reporting phrase was smaller than the 0.289-point gap across the full sample, suggesting that where the articles were published partly explains the overall gap.

**Table 2.** Mean overall ChatGPT scores for abstracts with and without a recognised “we” reporting phrase in the 15 journals with the most scored abstracts using such a phrase.

| *Journal* | *With a “we” phrase (%)* | *With a “we” phrase, mean (n)* | *Without a “we” phrase, mean (n)* | *Difference (points)* |
| --- | --- | --- | --- | --- |
| *Nature Communications* | 67.3% | 3.672 (1,951) | 3.650 (947) | +0.022 |
| *PNAS** | 65.4% | 3.674 (1,140) | 3.635 (603) | +0.039 |
| *Nature* | 67.8% | 3.890 (752) | 3.887 (357) | +0.002 |
| *Scientific Reports* | 44.8% | 3.354 (673) | 3.224 (830) | +0.130 |
| *eLife* | 69.9% | 3.699 (463) | 3.659 (199) | +0.040 |
| *Science* | 52.8% | 3.818 (336) | 3.797 (300) | +0.021 |
| *Monthly Notices of the Royal Astronomical Society* | 68.7% | 3.352 (322) | 3.369 (147) | −0.017 |
| *Current Biology* | 74.6% | 3.714 (320) | 3.651 (109) | +0.063 |
| *Cell Reports* | 77.7% | 3.666 (286) | 3.626 (82) | +0.040 |
| *PLOS One* | 27.9% | 3.179 (281) | 3.085 (725) | +0.094 |
| *Physical Review Letters* | 52.0% | 3.626 (278) | 3.632 (257) | −0.006 |
| *Nature Genetics* | 73.8% | 3.806 (206) | 3.840 (73) | −0.033 |
| *Cell* | 72.2% | 3.882 (192) | 3.855 (74) | +0.027 |
| *Journal of Neuroscience* | 57.4% | 3.591 (187) | 3.536 (139) | +0.054 |
| *Science Advances* | 55.1% | 3.686 (173) | 3.660 (141) | +0.026 |

* *Proceedings of the National Academy of Sciences (PNAS)*

### *Score differences within Nature Portfolio journals*

We repeated the comparison within each Nature Portfolio journal with at least 30 abstracts for both with and without a recognised “we” reporting phrase. Fourteen of the 58 journals met this threshold (Table 3). Mean overall ChatGPT scores were higher for abstracts with a recognised phrase in 11 journals, although the absolute difference was small. The largest differences were in Scientific Reports (+0.130 points) and Nature Medicine (+0.104 points). In Nature, 67.8% of abstracts contained a recognised phrase and both groups averaged about 3.89 points. Regarding the sensitivity of ChatGPT, the wording may make a small difference as Table 3 shows that the gaps were usually small when comparing different articles in the same journal. Hence part of the overall score gap may reflect how often authors use “we” reporting in journals where articles generally score highly.

**Table 3.** Mean overall ChatGPT scores for articles with and without a recognised “we” reporting phrase in their abstracts within Nature Portfolio journals in the REF 2021 sample.

| *Journal* | *With a “we” phrase (%)* | *With a “we” phrase, mean (n)* | *Without a “we” phrase, mean (n)* | *Difference (points)* |
| --- | --- | --- | --- | --- |
| *Nature Communications* | 67.3% | 3.672 (1,951) | 3.650 (947) | +0.022 |
| *Nature* | 67.8% | 3.890 (752) | 3.887 (357) | +0.002 |
| *Scientific Reports* | 44.8% | 3.354 (673) | 3.224 (830) | +0.130 |
| *Nature Genetics* | 73.8% | 3.806 (206) | 3.840 (73) | −0.033 |
| *Nature Geoscience* | 81.4% | 3.658 (166) | 3.658 (38) | +0.000 |
| *Nature Climate Change* | 66.0% | 3.502 (99) | 3.432 (51) | +0.070 |
| *Nature Materials* | 68.4% | 3.774 (91) | 3.763 (42) | +0.011 |
| *Nature Physics* | 70.7% | 3.828 (87) | 3.797 (36) | +0.031 |
| *Nature Chemistry* | 49.7% | 3.760 (83) | 3.765 (84) | −0.004 |
| *Nature Medicine* | 65.3% | 3.791 (79) | 3.688 (42) | +0.104 |
| *Nature Ecology and Evolution* | 66.1% | 3.736 (78) | 3.661 (40) | +0.075 |
| *Nature Microbiology* | 65.4% | 3.801 (68) | 3.793 (36) | +0.008 |
| *Nature Structural and Molecular Biology* | 60.7% | 3.851 (54) | 3.857 (35) | −0.006 |
| *Nature Nanotechnology* | 56.2% | 3.765 (41) | 3.761 (32) | +0.004 |

*Note.* Each journal had at least 30 articles in each group. Percentages use the total number of abstracts in each journal. Differences are the mean with a phrase minus the mean without one. The difference for *Nature Geoscience* was positive and rounded to 0.000 points.

### *ChatGPT scores after changing the reporting phrase*

We tested whether switching between “We show” and “The results show” changed the ChatGPT score for the same abstract. We used a more recent model ChatGPT-6.2 Sol for this experiment. We took the sample from REF 2021 Main Panel A to use the same assessment instructions used for this panel. Eligible abstracts used one of the two phrases once, at the start of a sentence and followed by “that”. We selected the 50 eligible abstracts with “The results show” that had the lowest earlier ChatGPT-5 mini scores. We then randomly selected 50 with “We show”, matching the number from each UoA. We prepared an edited version of each abstract and used the first 50 pairs for this exploratory analysis with 25 in each editing direction. We changed only the reporting phrase in each pair. We scored each version once in a separate Temporary Chat, starting with the original, to keep earlier ratings out of the conversation. We selected “Unpersonalized” to disable memory, custom instructions and plugins for each rating. For both versions, we used the Panel A prompt and the fractional scoring instructions (Thelwall, 2026a)

“We show” scored higher in 19 pairs, “The results show” scored higher in one pair, and 30 pairs had the same scores. Adding “We show” increased 12 out of 25 scores, lowered one and left 12 unchanged. Replacing “We show” lowered seven scores and left 18 unchanged. Across the 50 abstract pairs, versions using “We show” scored 0.084 points higher on average than versions using “The results show”. The difference in mean scores between the two versions was small, albeit statistically significant ($t=3.83$; $p<.001$). A limitation of this exploratory test was that we scored each version only once through the ChatGPT web interface. Hence, future studies could use APIs to obtain five independent scores per version and average them to reduce the possible variation between runs. They could also test more reporting phrases in a larger sample of abstracts or different journals and topics to see whether using “we” to report the same findings tends to produce higher scores.

## Conclusion

In answer to the first research question, mean ChatGPT scores varied with the phrase authors used to report their findings. All 20 phrases with the largest positive differences began with “we” or “our”. The “we” phrase had the higher mean in all ten comparisons of phrases that used the same verb in the full sample. For the second question, mean scores were highest for abstracts with two or more distinct “we” reporting phrases in all four REF panels. Most of the difference was between abstracts with one phrase and those with none. However, it is not clear if multiple “we” reporting signals increased the results or other factors influenced ChatGPT scores. For the third question, abstracts with a “we” reporting phrase had higher mean scores in all 31 REF UoAs with at least 30 abstracts in each group. For the fourth question, articles with a “we” reporting phrase tended to gain rank under ChatGPT relative to rankings based on departmental REF averages in 27 of those 31 subject areas.

One possible explanation for the higher mean ChatGPT scores associated with “we” reporting (Figures 1–3) might be that phrases such as “we show” make the authors’ contribution more explicit when ChatGPT assesses the title and abstract, even compared to phrases like “the results show”. Another reason might be that articles with and without these phrases differ in their topics, methods or where they are published. The use of “we” may also reflect guidance or styles from some high-impact journals (Nature, 2019). For instance, in an earlier REF 2021 study, the word “we” appeared in 91–99% of abstracts from Nature, Science, The Lancet and Cell, compared with 60.8% of all REF journal articles in that study (Thelwall et al., 2023a). Thus, if journals that favour this wording also publish articles that tend to score highly, their greater use of “we” reporting could contribute to the overall association between “we” reporting and higher ChatGPT score. The smaller score gaps within individual journals in our study are consistent with this explanation, whilst suggesting a residual ChatGPT preference for “we” reporting even within journals. Even for articles not published in these journals, researchers with experience of publishing them may consciously or unconsciously imitate their style, even for papers that are not quite good enough to be published in them.

### Acknowledgments

The first author was supported in part by the Economic and Social Research Council [grant number UKRI5713] through the UKRI Metascience Scientometrics Sandpit project Trustworthy AI for Peer Review: Developing and Validating Composite Research Quality Indicators. The second author was supported in part by the Economic and Social Research Council [grant number UKRI2101] through the UKRI Data for Metascience project LLMs Supporting Grant Peer Review.

# Appendix A. Reporting phrases

Table A1. The 128 reporting phrases found in at least 100 scored abstracts. Each count is the number of abstracts containing the phrase at least once, out of 98,807 scored abstracts. The phrases are listed alphabetically down the left column, then down the right, in the lowercase form used for matching

| *Reporting phrase* | *Abstracts* | *Reporting phrase* | *Abstracts* |
| --- | --- | --- | --- |
| analyses revealed | 185 | the study shows | 108 |
| analyses showed | 181 | these data demonstrate | 126 |
| analysis demonstrated | 112 | these data indicate | 125 |
| analysis identified | 179 | these data suggest | 292 |
| analysis indicated | 131 | these findings demonstrate | 169 |
| analysis revealed | 517 | these findings highlight | 163 |
| analysis reveals | 146 | these findings indicate | 189 |
| analysis showed | 396 | these findings suggest | 596 |
| analysis shows | 208 | these findings support | 155 |
| analysis suggests | 104 | these results demonstrate | 291 |
| data suggest | 110 | these results highlight | 130 |
| evidence suggests | 292 | these results indicate | 266 |
| experimental results show | 108 | these results show | 182 |
| experiments show | 128 | these results suggest | 651 |
| findings indicate | 127 | these results support | 119 |
| findings show | 113 | this article argues | 486 |
| findings suggest | 236 | this article shows | 106 |
| i argue | 923 | this paper argues | 259 |
| i conclude | 147 | this paper demonstrates | 136 |
| i show | 207 | this paper shows | 105 |
| i suggest | 186 | this study demonstrates | 325 |
| our data indicate | 152 | this study highlights | 164 |
| our data show | 151 | this study shows | 230 |
| our data suggest | 286 | this study suggests | 134 |
| our findings demonstrate | 179 | we also demonstrate | 208 |
| our findings highlight | 174 | we also find | 470 |
| our findings indicate | 217 | we also found | 255 |
| our findings reveal | 185 | we also identify | 103 |
| our findings show | 221 | we also show | 578 |
| our findings suggest | 603 | we argue | 2,247 |
| our findings support | 144 | we conclude | 1,981 |
| our results demonstrate | 436 | we confirm | 230 |
| our results highlight | 152 | we confirmed | 121 |
| our results indicate | 445 | we demonstrate | 4,191 |
| our results reveal | 196 | we demonstrated | 327 |

| *Reporting phrase* | *Abstracts* | *Reporting phrase* | *Abstracts* |
|---|---|---|---|
| our results show | 711 | we detect | 115 |
| our results suggest | 854 | we detected | 162 |
| our results support | 136 | we discover | 113 |
| our study shows | 105 | we discovered | 175 |
| results demonstrate | 133 | we document | 174 |
| results indicate | 153 | we establish | 388 |
| results show | 451 | we established | 106 |
| results showed | 136 | we find | 5,006 |
| results suggest | 114 | we found | 3,539 |
| simulations show | 105 | we further demonstrate | 119 |
| the analysis shows | 124 | we further show | 185 |
| the article argues | 343 | we have demonstrated | 119 |
| the article concludes | 406 | we have identified | 233 |
| the article shows | 115 | we have shown | 142 |
| the findings highlight | 122 | we highlight | 363 |
| the findings indicate | 142 | we identified | 1,560 |
| the findings reveal | 113 | we identify | 1,753 |
| the findings show | 195 | we illustrate | 488 |
| the findings suggest | 432 | we infer | 138 |
| the paper argues | 236 | we observe | 548 |
| the paper concludes | 388 | we observed | 777 |
| the paper shows | 107 | we prove | 561 |
| the results demonstrate | 302 | we provide | 293 |
| the results highlight | 123 | we report | 596 |
| the results indicate | 490 | we reveal | 417 |
| the results reveal | 124 | we show | 9,860 |
| the results show | 1,101 | we showed | 330 |
| the results showed | 354 | we suggest | 1,224 |
| the results suggest | 521 | we uncover | 147 |

**Table A2.** Reporting verbs and nouns used to identify phrases. Each column is a separate alphabetical list. The dictionary entries are in bold, followed by any additional forms searched. The matching rules also recognised “we” and “I” as subjects.

| *Verb families and forms (26)* | *Noun groups and forms (17)* |
| --- | --- |
| **argue**, argues, argued, arguing | **analysis**, analyses |
| **conclude**, concludes, concluded, concluding | **article**, articles |
| **confirm**, confirms, confirmed, confirming | **conclusion**, conclusions |
| **demonstrate**, demonstrates, demonstrated, demonstrating | **data** |
| **detect**, detects, detected, detecting | **estimate**, estimates |
| **discover**, discovers, discovered, discovering | **evidence** |
| **document**, documents, documented, documenting | **experiment**, experiments |
| **establish**, establishes, established, establishing | **finding**, findings |
| **find**, finds, found, finding | **investigation**, investigations |
| **highlight**, highlights, highlighted, highlighting | **measurement**, measurements |
| **identify**, identifies, identified, identifying | **observation**, observations |
| **illustrate**, illustrates, illustrated, illustrating | **outcome**, outcomes |
| **imply**, implies, implied, implying | **paper**, papers |
| **indicate**, indicates, indicated, indicating | **research** |
| **infer**, infers, inferred, inferring | **result**, results |
| **observe**, observes, observed, observing | **simulation**, simulations |
| **produce**, produces, produced, producing | **study**, studies |
| **prove**, proves, proved, proven, proving | |
| **provide**, provides, provided, providing | |
| **report**, reports, reported, reporting | |
| **reveal**, reveals, revealed, revealing | |
| **show**, shows, showed, shown, showing | |
| **suggest**, suggests, suggested, suggesting | |
| **support**, supports, supported, supporting | |
| **uncover**, uncovers, uncovered, uncovering | |
| **yield**, yields, yielded, yielding | |